\documentclass[aps,prb,reprint,nofootinbib,superscriptaddress]{revtex4-2}

\usepackage{amsmath,amssymb,bm}
\usepackage{braket}
\usepackage{graphicx}
\usepackage{xcolor}

\usepackage[colorlinks=true,linkcolor=blue,citecolor=blue,urlcolor=blue]{hyperref}
\begin{document}
	\title{Criticality of the Long-Range Nonreciprocal Ising Model}

	\author{Bo Zhang}
	\affiliation{Technical University of Munich, TUM School of Natural Sciences, Physics Department, 85748 Garching, Germany}
	\affiliation{Munich Center for Quantum Science and Technology (MCQST), Schellingstr. 4, 80799 M\"unchen, Germany}

	\author{Harald Schmid}
	\affiliation{Technical University of Munich, TUM School of Natural Sciences, Physics Department, 85748 Garching, Germany}
	\affiliation{Munich Center for Quantum Science and Technology (MCQST), Schellingstr. 4, 80799 M\"unchen, Germany}

	\author{Johannes Knolle}
	\affiliation{Technical University of Munich, TUM School of Natural Sciences, Physics Department, 85748 Garching, Germany}
	\affiliation{Munich Center for Quantum Science and Technology (MCQST), Schellingstr. 4, 80799 M\"unchen, Germany}

	\date{\today}

	\begin{abstract}
		Nonreciprocal interactions break detailed balance and give rise to new nonequilibrium phases of matter. In the nonreciprocal Ising model, Avni \textit{et al.} [Phys.\ Rev.\ Lett.\ \textbf{134}, 117103 (2025)] found an oscillating swap phase which is only stable above two dimensions, whereas static order is destroyed in any finite dimension. We study how this picture changes for a one-dimensional Ising chain with long-range couplings $1/r^\alpha$. In equilibrium, critical properties of the long-range chain essentially correspond to those of a short-range model in an effective dimension. Using Monte Carlo simulations, we find that the swap phase persists for $\alpha<2$, like the static order of its equilibrium counterpart, with mean-field exponents for $\alpha<3/2$ and exponents deviating from long-range Ising toward long-range XY for $3/2<\alpha<2$. This is consistent with an effective field theory, which maps the transition into the swap phase onto an effective equilibrium long-range O(2) model. Simulations for static order, in contrast, support stability only for $\alpha<1$ which is consistent with a simple Peierls argument. Our work establishes the interplay of long-range interactions and nonreciprocity as a rich playground for critical phenomena.
	\end{abstract}

	\maketitle

	\section{Introduction}
	\label{sec:intro}

	Nonreciprocal interactions are of great interest for nonequilibrium phases of matter, because they break with the conventional paradigms of statistical physics, which rest on detailed balance~\cite{vanKampen.2007,Marro.1999,Tauber.2014,Sieberer.2015,Fruchart.2026}. In the absence thereof, new nonequilibrium states arise, most prominently many-body states that oscillate in time~\cite{Fruchart.2021,Fruchart.2026,pbtn-wsgv}. The critical dynamics of such states are expected to lie outside the Hohenberg--Halperin classification, which sorts their dynamics based on symmetry alone~\cite{Hohenberg.1977,Daviet.2024,Zelle.2024}.

	Recently, Avni \textit{et al.}~introduced nonreciprocity into the \textit{Drosophila} of statistical physics, the Ising model~\cite{Avni.2025PRL,Avni.2025}. In their two-species model with nearest-neighbor interactions, spins align within each species, whereas between the species one favors alignment and the other anti-alignment. Mean-field theory predicts a paramagnetic, a ferromagnetic, and an oscillatory ``swap'' phase, in which the magnetizations of the two species oscillate in time [Fig.~\ref{Model_Demonstration}(b)]. Fluctuations change this picture qualitatively. Static order is destroyed by nonreciprocity in \textit{any} finite dimension $d$ for short-range interactions. The swap phase, in contrast, survives for $d\geq3$, with XY exponents at the transition in $d=3$, but is destroyed below~\cite{Avni.2025PRL,Avni.2025}. This threshold follows from a Mermin--Wagner theorem in time~\cite{Mermin.1966,Hohenberg.1967,Avni.2025PRL,Fruchart.2026} which can be understood from viewing the position along the limit cycle as a  soft mode, whose fluctuations destroy the oscillations in two dimensions or less. Nonreciprocal Ising models have since been extended to other settings and serve as minimal examples of new universal phenomena~\cite{GarciaLorenzana.2024,Chakraborty.2026}.

	In reciprocal systems, mean-field theory is exact above the upper critical dimension ($d=4$ for the Ising model), while below, fluctuations change the critical exponents. The nonreciprocal Ising model behaves differently. In the mean-field limit, where the dynamics reduces to two collective magnetizations, both static and oscillating order exist. With short-range couplings in finite dimensions, however, fluctuations destabilize static order in any dimension, and oscillating order below three dimensions~\cite{Avni.2025PRL,Avni.2025}.

Here, we ask how the behavior changes in the presence of long-range interactions $J(r)\propto r^{-\alpha}$ that interpolate between the mean-field and short-range cases. The motivation comes from the rich physics of the long-range reciprocal Ising chain which we briefly summarize. Thouless and Dyson showed that for $\alpha\leq 2$, it orders at finite temperature~\cite{Thouless.1969,Dyson.1969}, while for $\alpha<1$ mean-field theory becomes exact~\cite{Frohlich.1982,Aizenman.1988}. The seminal work by Fisher \textit{et al.}~predicted that its critical exponents change continuously with $\alpha$ in the range $3/2\leq \alpha\leq 2$ from mean-field to long-range values~\cite{PhysRevLett.29.917,Sak.1973}, as confirmed by Monte Carlo simulations~\cite{Luijten_1996,Luijten.1997,Luijten.2002,Angelini.2014}. At $\alpha=2$, the transition becomes of the Kosterlitz--Thouless type~\cite{Anderson.1970,Kosterlitz.1976,Aizenman.1988}. The key insight is that the chain behaves like a short-range model with an effective dimension~\cite{Angelini.2014,Defenu.2015,Solfanelli.2024}
	\begin{equation}
		d_{\rm eff}=\frac{2}{\alpha-1}.
	\end{equation}
	For $\alpha<3/2$, which corresponds to $d_{\rm eff}>4$, the critical exponents assume their mean-field value~\cite{PhysRevLett.29.917}, while for $\alpha>2$ the model is effectively short-range~\cite{Defenu.2023}. Criticality~\cite{Gupta.2012,Defenu.2020,Defenu.2023,Xiao.2025,Pagni.2026aging,Pagni.2026,Pan.2026,Yao.2025,Walther.2026,Giachetti.2026} and collective modes~\cite{PhysRevResearch.5.033038} in long-range systems remain under active investigation.

	Does the dictionary between interaction range and dimension survive nonreciprocal interactions?
	Since the nonreciprocal Ising model has two ordered phases, it also has two lower critical dimensions. More generally, the interplay of nonreciprocity and long-range interactions calls for exploring their universality classes.

	In this work, we address these questions for the one-dimensional long-range nonreciprocal Ising model [Fig.~\ref{Model_Demonstration}(a)] with Monte Carlo simulations and field theory calculations. We find that each phase has its own critical dimension [Fig.~\ref{fig:phase diagram}(a)]. Our data are consistent with static order for $\alpha<1$, in contrast to the reciprocal long-range Ising chain which orders up to $\alpha=2$. We explain this threshold with a simple Peierls argument. Our data are further consistent with a stable swap phase for $d_{\rm eff}>2$, where its coherence time grows with system size. The transition from the paramagnet is continuous, with exponents compatible with mean field for $d_{\rm eff}>4$ and departing from long-range Ising toward long-range XY universality for $d_{\rm eff}<4$   [Fig.~\ref{fig:phase diagram}(b)]. We derive an effective field theory in a rotating frame which maps the model to effectively reciprocal dynamics. It takes the form of model A in the Hohenberg--Halperin classification, with an emergent U(1) symmetry and a stationary state of a long-range O(2) Hamiltonian, to which the dictionary applies.

	\section{Model and phase diagrams}
	\label{sec:model}

\begin{figure}[t!]
		\centering
		\includegraphics[width=1\linewidth]{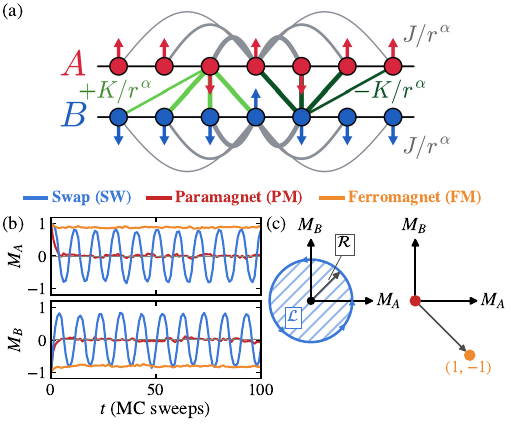}
		\caption{
			Long-range nonreciprocal Ising chain.
			(a) Sketch of the two-species model. (b) Magnetization dynamics of a single realization in the paramagnetic (red), ferromagnetic (orange), and swap (blue) phases. (c) Sketch of the trajectories in the $(M_A,M_B)$ plane: limit cycle in the swap phase (left), fixed points in the paramagnetic and ferromagnetic phases (right). Parameters: (b) $\alpha=0.5$, $N=1000$, PM: $(J,K)=(0.3,0.1)$, FM: $(1.5,0.1)$, and SW: $(1.5,1)$, see crosses in Fig.~\ref{fig:phase diagram}(c).}
		\label{Model_Demonstration}
	\end{figure}

	We consider two one-dimensional chains of Ising spins $\sigma_i^\mu=\pm 1$, one for each species $\mu=A,B$, with sites $i=1,\dots,N$ and periodic boundary conditions. A configuration is denoted by $\vec{\sigma}=\{\sigma_i^A, \sigma_i^B\}$. We use Glauber dynamics with a transition rate for flipping one spin, $\sigma_i^\mu \rightarrow -\sigma_i^\mu$,
	\begin{equation}
		w_i^\mu(\vec{\sigma}'|\vec{\sigma}) = \frac{1}{2} \left[ 1-\tanh \left( \frac{\beta }{2} (E_i^\mu(\vec{\sigma}')-E_i^\mu(\vec{\sigma}))\right) \right],
		\label{glauberrate}
	\end{equation}

	where $\vec{\sigma}'$ is the configuration after the flip and
	\begin{equation}
		\begin{aligned}
			E_i^{\mu}(\vec{\sigma}) ={}& -\frac{J}{\mathcal{N}_{\alpha}}\sum_{j\neq i}^{N}
			\frac{\sigma_i^{\mu}\,\sigma_j^{\mu}}{(\frac{N}{\pi})^\alpha\sin^{\alpha}\!\left(\frac{\pi}{N}|i-j|\right)} \\
			& -\frac{K_{\mu}}{\mathcal{N}_{\alpha}}\sum_{j\neq i}^{N}
			\frac{\sigma_i^{\mu}\,\sigma_j^{\overline{\mu}}}{(\frac{N}{\pi})^\alpha\sin^{\alpha}\!\left(\frac{\pi}{N}|i-j|\right)},
			\label{Longrange_selfish_energy}
		\end{aligned}
	\end{equation}
	is the long-range ``selfish'' energy ($\overline{\mu}$ denotes the other species). The energy is kept extensive by the Kac factor~\cite{Kac.1963}
	\begin{equation}
		\mathcal{N}_{\alpha}=\sum_{r=1}^{N-1}\frac{1}{(\frac{N}{\pi})^\alpha\sin^{\alpha}\!\left(\frac{\pi}{N}r\right)}.
		\label{Kac_factor}
	\end{equation}
	As sketched in Fig.~\ref{Model_Demonstration}(a), spins of the same species interact reciprocally with strength $J>0$, whereas spins of different species interact nonreciprocally with $K_A=-K_B=K>0$. Spins of species $A$ favor alignment with those of $B$, while spins of $B$ favor anti-alignment with those of $A$. Since each spin lowers only its own selfish energy, the dynamics does not derive from a global potential and breaks detailed balance~\cite{Avni.2025PRL}.
	Both couplings decay as the same power law with exponent $\alpha$, written in the form appropriate for periodic boundary conditions. In the following, we set the inverse temperature to $\beta=1$.

	We simulate the dynamics with Monte Carlo. The time $t$ is measured in Monte Carlo sweeps, where one sweep consists of $N_\mathrm{MC}=2N$ attempted single-spin flips, i.e., one per spin on average. All runs start from the fully ordered state; the burn-in protocols are given in App.~\ref{app:montecarlo}.

	\begin{figure*}[!t]
		\centering
		\includegraphics[width=1\linewidth]{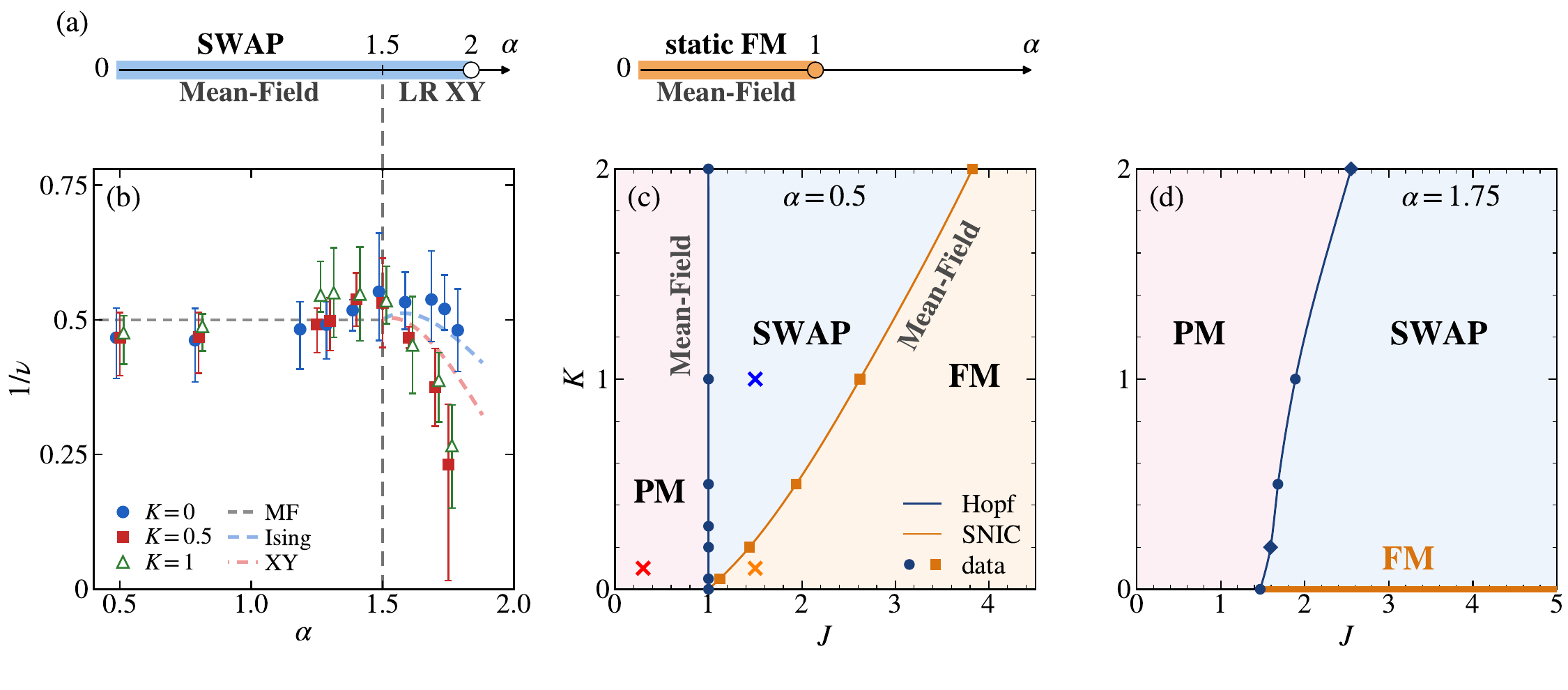}
		\caption{Phases and universality classes. (a) Range of $\alpha$ in which the static ferromagnet and the swap phase are stable for $K>0$, with the conjectured universality classes of the transitions into them. (b) Correlation-length exponent $1/\nu$ at the transition out of the paramagnet versus $\alpha$. Dashed lines: mean-field, long-range Ising, and long-range XY predictions of the second-order $\epsilon$ expansion~\cite{PhysRevLett.29.917}. Vertical dashed line: $\alpha=3/2$. (c,d) Phase diagrams at $\alpha=0.5$ and $1.75$. Symbols show Monte Carlo transition points (Sec.~\ref{sec:exponent analysis} and App.~\ref{app:mf_phase_diagram}). Diamonds denote finite-size estimates from the largest system-size pair $(1600,3200)$. Lines interpolate the data. Crosses mark the parameters of Fig.~\ref{Model_Demonstration}(b). Error bars from bootstrap include fit variation (App.~\ref{app:montecarlo}).
		}
		\label{fig:phase diagram}
	\end{figure*}

	Figure~\ref{Model_Demonstration}(b) shows time traces of the magnetizations
	\begin{equation}
		M_\mu(t)=\frac{1}{N}\sum_{i=1}^{N}\sigma_i^\mu(t)
		\label{eq:magnetization}
	\end{equation}
	at $\alpha=0.5$. We find three characteristic behaviors:
	(i) For small $J$ and $K$, the magnetizations quickly relax to zero, corresponding to a paramagnetic phase.
	(ii) For $J\gtrsim1$ and $K\ll1$, the magnetizations become static with $M_A\neq M_B$, corresponding to a ferromagnetic phase with static order.
	(iii) For $J\gtrsim1$ and larger $K$, the magnetizations oscillate in time with a locked phase shift between $M_A$ and $M_B$. Such persistent oscillations are a hallmark of broken detailed balance and have been identified as the swap phase in the short-range model~\cite{Avni.2025PRL,Avni.2025}.

	We distinguish the three phases by two order parameters~\cite{Avni.2025PRL,Avni.2025},
	\begin{align}
		R &= \Big\langle \sqrt{\tfrac{1}{2}\left(M_A^2+M_B^2\right)} \Big\rangle,
		\label{eq:order_parameter_R}
		\\
		\mathcal{L} &= \big\langle M_B\partial_t M_A - M_A\partial_t M_B\big\rangle,
		\label{eq:order_parameter_L}
	\end{align}
	where $\langle\cdot\rangle=\langle\cdot\rangle_{t,\Omega}$ denotes the average over time in the steady state and over independent realizations. Both characterize the trajectory in the $(M_A,M_B)$ plane, see Fig.~\ref{Model_Demonstration}(c). The magnetization amplitude $R$ is proportional to the radius of the limit cycle in this plane. It is nonzero in both the ferromagnetic and the swap phases, and vanishes in the paramagnetic phase. The phase-space angular momentum $\mathcal{L}$ measures the rotation of the trajectory and is proportional to the area enclosed by the limit cycle per period. It is therefore nonzero only in the swap phase.

	Figure~\ref{fig:phase diagram}(c,d) shows the phase diagrams at two representative values of $\alpha$, which we have mapped out by finite-size scaling of $R$ and $\mathcal{L}$ (details in Sec.~\ref{sec:exponent analysis} and App.~\ref{app:mf_phase_diagram}). For $\alpha=0.5$ [Fig.~\ref{fig:phase diagram}(c)], all three phases appear. In the reciprocal limit, the paramagnet--ferromagnet transition occurs at $J_c=1$, as in the equilibrium Ising model. For $K>0$, the paramagnet becomes unstable at the same $J_c=1$, independent of $K$. The transition occurs through a Hopf bifurcation into the swap phase, in which the magnetizations follow a limit cycle. Upon further increasing $J$ at fixed $K$, the limit cycle is destroyed, and the system enters the ferromagnetic phase with static order. This transition occurs through a saddle-node on an invariant circle (SNIC) bifurcation~\cite{Strogatz.2018}. With increasing $K$, the swap phase expands at the expense of the ferromagnet. We find that for $\alpha<1$, the phase diagrams are in excellent agreement with mean-field theory (App.~\ref{app:mf_phase_diagram}).

	For $\alpha=1.75$ [Fig.~\ref{fig:phase diagram}(d)], only the paramagnetic and the swap phases appear for $K>0$. The ferromagnet survives only on the reciprocal line, now with $J_c>1$. The paramagnet is stable for $J\ll1$, the swap phase for $J\gg1$. With increasing nonreciprocity, the paramagnet wins over the swap phase. This phase diagram qualitatively agrees with that of the short-range model in $d\geq3$~\cite{Avni.2025PRL,Avni.2025}, in which static order is unstable in any finite dimension. At $\alpha=0.5$, in contrast, the phase diagram agrees with mean-field theory, including the ferromagnet.

	\section{Stability analysis}
	\label{Sec: Stability analysis}

	\subsection{Ferromagnet}
\begin{figure}[!tbp]
		\centering
		\includegraphics[width=1\linewidth]{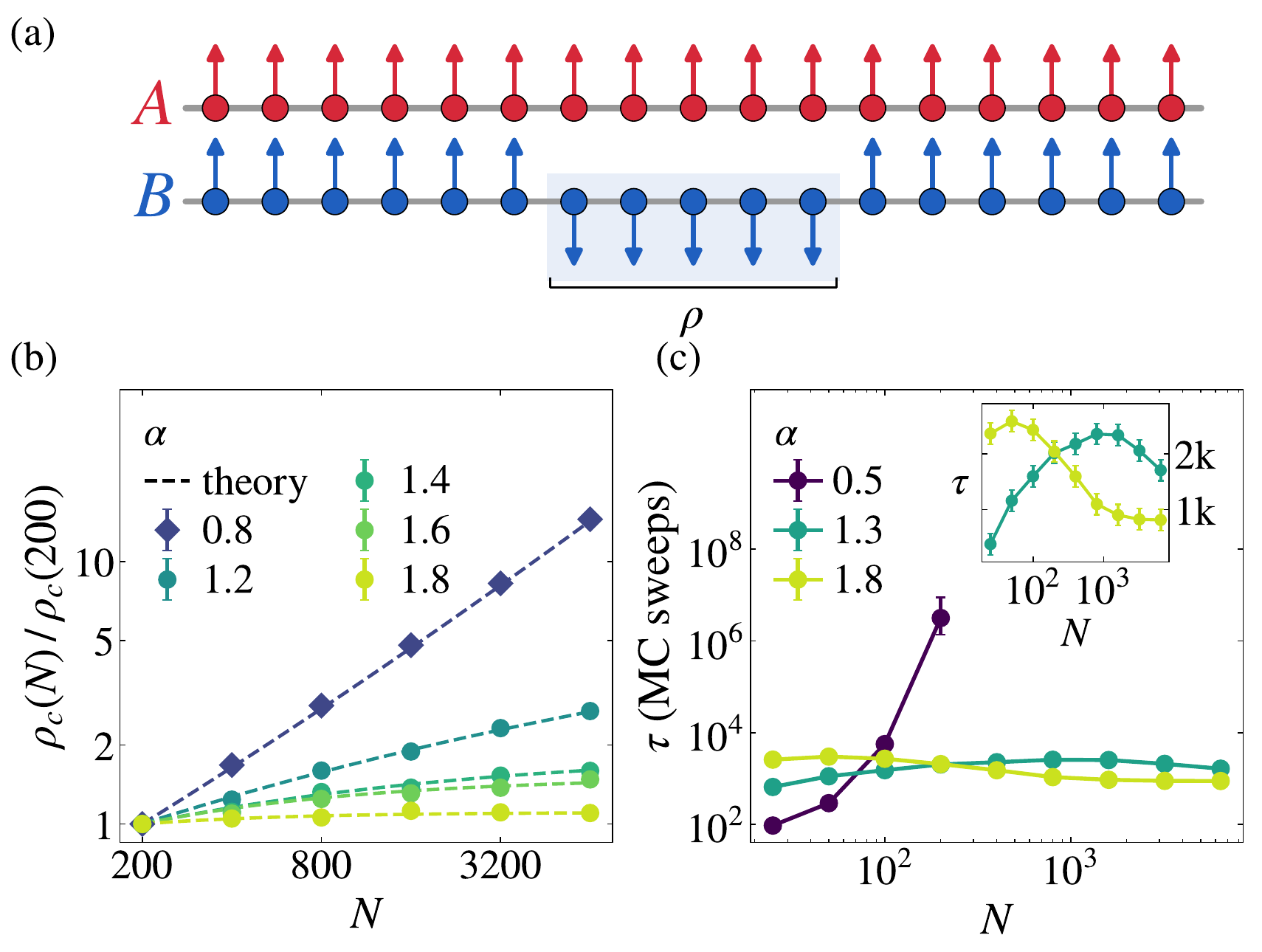}
		\caption{Stability of static order. (a) Droplet experiment: in the ordered state, a domain of $\rho$ consecutive $B$ spins is reversed. (b) Critical droplet size $\rho_c(N)$, normalized to $N=200$, for several $\alpha$. Dashed lines: maximum of the lattice sum, Eq.~\eqref{eq:droplet_energy}. (c) Escape time $\tau$ of the ordered state versus $N$. Inset: $\alpha=1.3$ and $1.8$ on an enlarged scale. Parameters for (b): $(\alpha= 0.8,J=5.4,K=3.0), (1.2,4.0,1.5), (1.4,3.8,1.0), (1.6,3.0,0.3), (1.8,3.8,0.3)$. For each $N$, $\rho$ takes $10$ values around the prediction, with $200$ runs each. For (c): $(0.5,5.4,3.0),(1.3,6.6,3.0),(1.8,3.0,0.3)$. 64 independent runs for each $N$. Error bars from bootstrap in (b) use a fixed normalization. In (c) they show $68\%$ Poisson intervals for the escape rate, converted to times.
		}
		\label{fig:critical droplet size}
	\end{figure}

	To locate the range of $\alpha$ in which static order becomes unstable for $K>0$, we perform a droplet experiment [Fig.~\ref{fig:critical droplet size}(a)].
	We seed a domain of $\rho$ consecutive reversed $B$ spins in the ordered state and run the full nonreciprocal dynamics until the domain either shrinks back or grows. The critical droplet size $\rho_c$, which we define by the growth probability $1/2$, separates the two outcomes. For $\alpha<1$, the critical droplet size keeps growing with the system size, whereas for $\alpha>1$ it approaches a finite value [Fig.~\ref{fig:critical droplet size}(b)]. At $\alpha=1.2$ the lattice sum below predicts appreciable finite-size effects even at $N=10^7$. The escape time $\tau$ of the ordered state, i.e., the mean time until the magnetization of species $B$ reverses its sign, shows the same dichotomy [Fig.~\ref{fig:critical droplet size}(c)]. For $\alpha<1$, it grows exponentially with the system size, whereas for $\alpha>1$ it reaches a maximum and then decreases toward a value independent of system size. These results are consistent with static order being stable only for $\alpha<1$ [Fig.~\ref{fig:phase diagram}(a)].

	\begin{figure}[!tbp]
		\centering
		\includegraphics[width=1\linewidth]{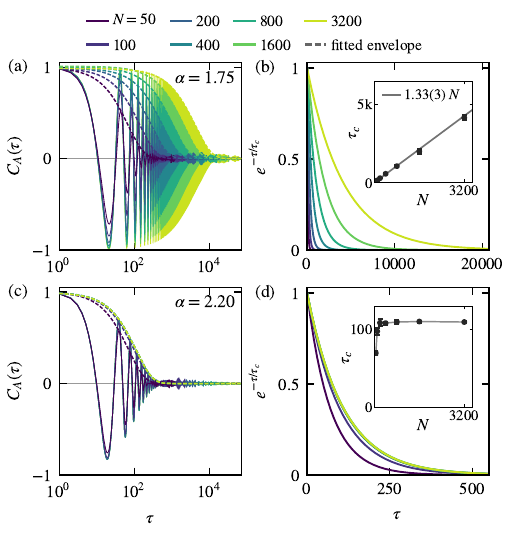}
		\caption{Stability of temporal order in the swap phase. (a,c) Autocorrelation function, Eq.~\eqref{tempor_correlation}, for the values of $\alpha$ indicated. Dashed lines: fitted envelopes for different system sizes. (b,d) Exponential envelopes fitted to the positive peaks. Inset: coherence time $\tau_c$ versus $N$ with the linear fit $\tau_c\simeq1.33N$. Parameters: $K=1$, $J=2.8$, average over time and 16 realizations for each $N$. Error bars from bootstrap over realizations.}
		\label{fig:decay_temporal_correlate}
	\end{figure}

	This threshold can be explained by a simple Peierls argument. We work in the limit of strong reciprocal and weak nonreciprocal coupling. In the ordered state with all spins pointing up, the $B$ spins are slightly frustrated, while the $A$ spins are satisfied. The $A$ spins can then be treated as frozen and, through the nonreciprocal coupling, act on the $B$ spins as a uniform magnetic field. The $B$ spins then form an equilibrium long-range Ising chain in a field, so that the stability of the ordered state is governed by a free energy. Seeding a droplet $C$ of $\rho$ reversed spins in the ordered background of $B$ changes the energy by
	\begin{equation}
		\Delta E(\rho) = \frac{2J}{\mathcal{N}_\alpha}\sum_{i\in C}\sum_{j\notin C}\frac{1}{(\frac{N}{\pi})^\alpha\sin^{\alpha}\!\left(\frac{\pi}{N}|i-j|\right)}
		- 2K\rho .
		\label{eq:droplet_energy}
	\end{equation}
	The first term is the domain-wall cost of the broken bonds within the chain, and the second term is the energy gain in the field of the frozen spins generated by the nonreciprocity. For $\alpha<1$, the Kac factor grows with the system size and each spin couples to the whole chain. Cost and gain then both grow linearly with the droplet size, $\Delta E\simeq2(J-K)\rho$, which is positive for $J>K$. At finite temperature, the frozen-$A$ mean-field condition for metastability is $K<Jm_s-\operatorname{artanh}m_s$ with $m_s=\sqrt{1-1/J}$, which approximates the mean-field SNIC line [Fig.~\ref{fig:phase diagram}(c)]. The bonds within the droplet reduce the cost by $\propto J\rho^{2-\alpha}/N^{1-\alpha}$, so that $\Delta E$ has a maximum at a droplet size which increases with $N$. For $\alpha>1$, the Kac factor stays finite, and the cost grows sublinearly, while the gain is linear, $\Delta E \sim J\rho^{2-\alpha}- 2K\rho$ for $1<\alpha<2$. The entropy gain can be estimated by counting all positions for inserting a droplet of size $\rho$, which gives  $\Delta S\simeq \ln N$ for $N\gg \rho$. It grows only logarithmically with $N$ and does not depend on the droplet size, so that it does not affect the stability of large droplets for $\alpha>1$. For $\alpha<1$, the configurational entropy of the droplet lowers the barrier, but it does not change its growth with $N$. This argument thus suggests stability for $\alpha<1$ and instability for $\alpha>1$. In the reciprocal case, by contrast, any growing domain-wall cost stabilizes order, which gives the threshold $\alpha=2$.

	For $\alpha<1$, the nucleation barrier grows linearly with the system size. The mean-field free-energy barrier of the $B$ chain in the field of the frozen $A$ spins is consistent with the observed exponential growth of the escape time [Fig.~\ref{fig:critical droplet size}(c)]. The escape time thus diverges exponentially with the system size, and static order is stable. For $\alpha>1$, in contrast, the gain wins for large droplets, and $\Delta E$ reaches its maximum at the finite critical size
	\begin{equation}
		\rho^*\propto(J/K)^{1/(\alpha-1)}.
	\end{equation}
	Both $\rho^*$ and the barrier are independent of the system size. The escape time decreases due to the entropy increase with $N$, and static order is destroyed in the thermodynamic limit. The maximum of Eq.~\eqref{eq:droplet_energy} reproduces the measured critical droplet sizes well [dashed lines in Fig.~\ref{fig:critical droplet size}(b)].

	\begin{figure}[!tbp]
		\centering
		\includegraphics[width=1.0\linewidth]{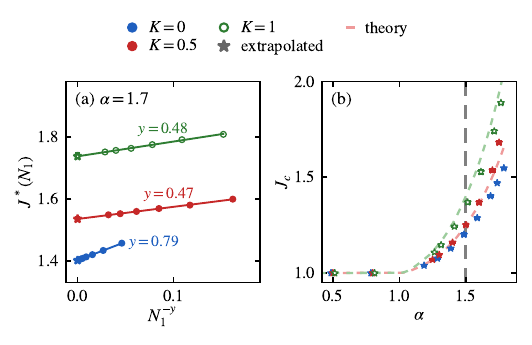}
		\caption{Transition out of the paramagnet. (a) Extrapolation of the Binder crossings $J^*$, Eq.~\eqref{Critical J_c extrapo}, at $\alpha=1.7$. (b) Critical coupling $J_c$ versus $\alpha$. Dashed lines: prediction of the effective field theory, Eq.~\eqref{Calibration}, calibrated at $K=0$. Vertical dashed line: $\alpha=3/2$. $N_1$ denotes the smaller system size of each pair $(N_1,2N_1)$. Stars show the fitted intercepts in (a) and the extrapolated estimates in (b). Error bars from bootstrap include fit variation.}

		\label{Binder_crossing_J_c}
	\end{figure}

	\subsection{Swap Phase}

	We further determine the stability of the swap phase in the thermodynamic limit by studying the temporal autocorrelation function
	\begin{equation}
		C_{M_{\mu}}(\tau) = \left\langle\frac{\langle \delta M_{\mu}(t)\,\delta M_{\mu}(t + \tau) \rangle_t}{\langle \delta M_{\mu}(t)^2 \rangle_t}\right\rangle_\Omega,
		\label{tempor_correlation}
	\end{equation}
	with $\delta M_\mu=M_\mu-\langle M_\mu\rangle_t$. In the swap phase, the correlations oscillate in time and decay for any finite system size [Fig.~\ref{fig:decay_temporal_correlate}(a,c)]. We extract the envelope function, which is well fitted by
	\begin{equation}
		\tilde{C}_{M_{\mu}}(\tau) \propto e^{-\frac{\tau}{\tau_c}},
		\label{envelope_func_tempor}
	\end{equation}
	with the coherence time $\tau_c$ [Fig.~\ref{fig:decay_temporal_correlate}(b,d)]. For $\alpha<2$, the coherence time $\tau_c \propto N$ increases linearly for large system sizes, whereas for $\alpha>2$ it quickly saturates and becomes independent of $N$ [Fig.~\ref{fig:decay_temporal_correlate}(b,d)]. This is consistent with long-range temporal order surviving in the thermodynamic limit only for $\alpha<2$. Our effective field theory in Sec.~\ref{Sec:effect-field} provides a qualitative understanding of this.

	\section{Critical exponent analysis}
	\label{sec:exponent analysis}

	We now determine the universality class of the transition between the paramagnet and the ordered phase, i.e., the swap phase for $K>0$ and the ferromagnet for $K=0$. We first locate it by the crossings of the Binder cumulant~\cite{Binder.1981}
	\begin{equation}
		U = 1 - \frac{\langle (M_A^2+M_B^2)^2 \rangle}{3\langle M_A^2+M_B^2 \rangle^2}.
		\label{Binder_cumlant}
	\end{equation}

	\begin{figure*}[!t]
		\centering
		\includegraphics[width=\linewidth]{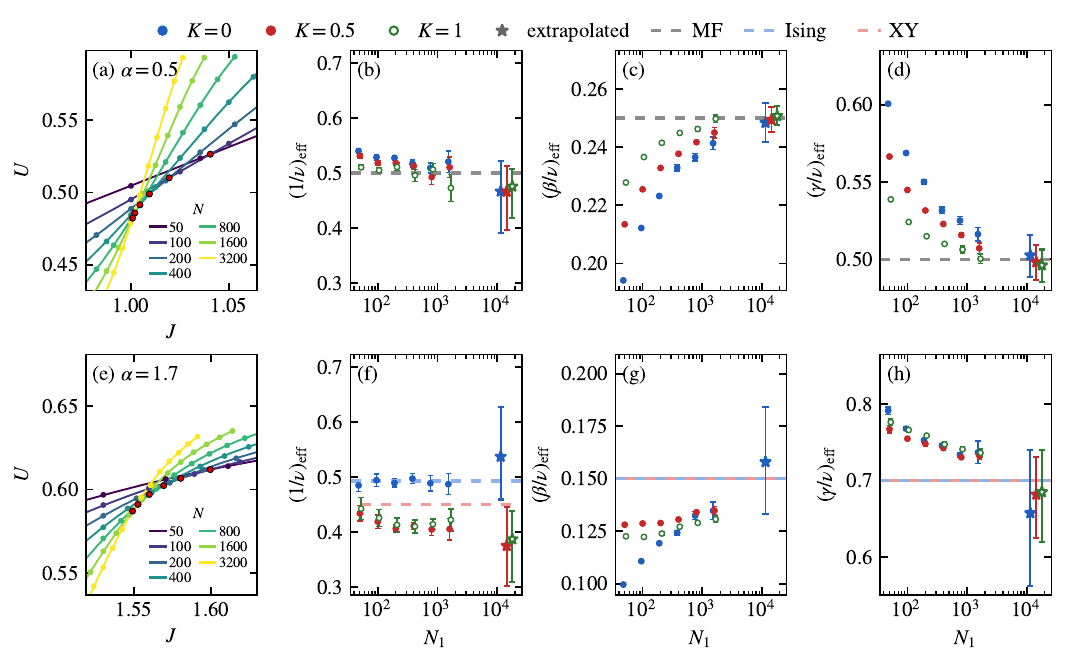}
		\caption{Effective exponents. First row at $\alpha=0.5$: (a) Binder cumulants at $K=0.5$ with the crossings of the pairs $(N_1,2N_1)$. (b--d) Effective exponents, Eq.~\eqref{Critical Exponent extrapo}, versus $N_1$. Stars on the right show extrapolations satisfying the criterion in App.~\ref{app:montecarlo}. Error bars from bootstrap include fit variation. Dashed line: Mean-field prediction. Second row at $\alpha=1.7$ (e--h): Binder crossings and effective exponents. Dashed lines: long-range Ising and XY predictions~\cite{PhysRevLett.29.917}, exact for $\beta/\nu$ and $\gamma/\nu$, where they coincide, and from the second-order $\epsilon$ expansion for $1/\nu$.
			\label{Visualdrift_eff_critic}
		}
	\end{figure*}
	The Binder cumulants of a chain and one twice as long cross at a coupling $J^*$~\cite{Nightingale.1976,Binder.1981}, which drifts with the system size. We extrapolate it to infinite size as
	\begin{equation}
		J^*=J_c+c_1N^{-y},
		\label{Critical J_c extrapo}
	\end{equation}
	with the drift exponent $y$ as a fit parameter, see Fig.~\ref{Binder_crossing_J_c}(a). For $\alpha<1$, we find $J_c\simeq1$ independent of $K$, as predicted by mean-field theory (see Sec.~\ref{Sec:effect-field}). For $\alpha>1$, $J_c$ increases with both $\alpha$ and $K$ [Fig.~\ref{Binder_crossing_J_c}(b)]: a shorter interaction range and a stronger nonreciprocity both weaken the alignment between distant spins, so that ordering requires a stronger coupling~\cite{Avni.2025,Dyson.1969}. The bending of the Hopf line agrees with the prediction of our effective field theory where the shift of $J_c$ is small (Sec.~\ref{Sec:effect-field}).

	To extract the critical exponents, we use the order parameter $R$, the slope $\partial_J U$ of the Binder cumulant, and the susceptibility $\chi=N\big(\langle M_A^2+M_B^2\rangle/2-R^2\big)$. Near the transition, each of these quantities $\mathcal{O}$ obeys the finite-size scaling form~\cite{Binder.1981,Amit.2005}
	\begin{equation}
		\mathcal{O}_N = N^{\kappa_\mathcal{O}}\, f_\mathcal{O}\!\left((J-J_c)N^{1/\nu}\right),
		\label{Scaling_general}
	\end{equation}
	up to corrections of order $N^{-w}$, with the leading correction-to-scaling exponent $w$. The critical exponent is denoted by $\kappa_\mathcal{O}=-\beta/\nu$, $1/\nu$, and $\tilde{\gamma}$ for the order parameter, the slope of the Binder-cumulant, and the susceptibility, respectively. Comparing a chain with one twice as long at their crossing yields the effective exponents~\cite{Ballesteros.1996,Ballesteros.1998}
	\begin{equation}
		\kappa_{\mathcal{O}}^*=\log_2\frac{\mathcal{O}_{2N}(J^*)}{\mathcal{O}_{N}(J^*)}= \kappa_{\mathcal{O}}+c_2N^{-w},
		\label{Critical Exponent extrapo}
	\end{equation}
	which we extrapolate to infinite size. Since $\chi$ is built from the second moments of the magnetization, which scale as $N^{-2\beta/\nu}$, Eq.~\eqref{Scaling_general} gives $\tilde{\gamma}=1-2\beta/\nu$ exactly, for reciprocal and nonreciprocal dynamics alike. As in equilibrium, we denote $\tilde{\gamma}$ by $\gamma/\nu$; without a fluctuation-dissipation relation, however, $\chi$ measures only the fluctuations of the magnetization and not its response to a field.

\begin{figure}[!tbp]
		\centering
		\includegraphics[width=1\linewidth]{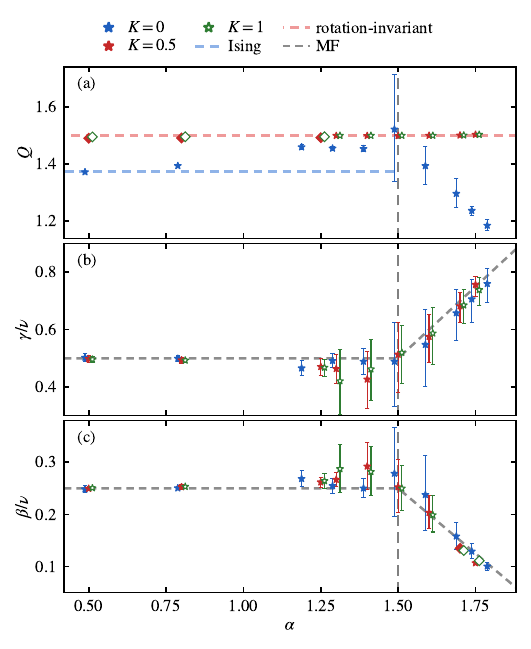}
		\caption{Universality of the transition out of the paramagnet versus $\alpha$. (a) Ratio $Q$, Eq.~\eqref{Symmetry_Ratio}, at the transition. Dashed lines: two independent mean-field Ising chains (blue) and any rotation-invariant distribution (red). (b,c) Exponent ratios. Dashed lines: mean-field and exact long-range values~\cite{PhysRevLett.29.917}. Vertical dashed line: $\alpha=3/2$. Stars show extrapolated values. Diamonds denote finite-size estimates from the largest system-size pair $(1600,3200)$. Error bars from bootstrap include fit variation.}
		\label{summary_3x1}
	\end{figure}

	Figure~\ref{Visualdrift_eff_critic} shows this extrapolation at two representative ranges. At $\alpha=0.5$, the effective exponents converge to their mean-field values for both the reciprocal and the nonreciprocal chain [Fig.~\ref{Visualdrift_eff_critic}(b--d)]. As in equilibrium above the upper critical dimension, finite-size scaling in the system size $N$ yields $\nu^*=2$~\cite{Brezin:1985xx,Luijten_1996,e26060509}. At $\alpha=1.7$, the exponents clearly deviate from mean field [Fig.~\ref{Visualdrift_eff_critic}(f--h)]. The correlation-length exponent changes qualitatively with nonreciprocity. We compare it with the second-order $\epsilon$ expansion for long-range interactions~\cite{PhysRevLett.29.917}, see App.~\ref{app:fmn}. In the reciprocal case, $1/\nu$ follows the prediction for the long-range Ising universality class, whereas in the nonreciprocal case it departs from it toward the long-range XY universality class. The remaining differences may stem from the truncation of this expansion, which is not exact for $1/\nu$. The ratios $\gamma/\nu$ and $\beta/\nu$, in contrast, are known exactly in the long-range regime and are the same for Ising and XY symmetry~\cite{PhysRevLett.29.917}. Figures~\ref{fig:phase diagram}(b) and \ref{summary_3x1}(b,c) show the overall crossover from mean-field to long-range behavior near $\alpha=3/2$, with residual deviations at the accessible sizes.

	The symmetry of the transition can be probed directly by the ratio
	\begin{equation}
		Q=\frac{2\langle M_A^4+M_B^4\rangle}{\langle (M_A^2+M_B^2)^2\rangle}
		\label{Symmetry_Ratio}
	\end{equation}
	at the transition [Fig.~\ref{summary_3x1}(a)]. For two decoupled Ising chains at $K=0$ and within mean-field theory, each magnetization has $\langle M_\mu^4\rangle/\langle M_\mu^2\rangle^2\approx2.19$ at the critical point~\cite{Brezin:1985xx}, such that $Q\approx1.37$. In the reciprocal case, the data approach this value for $\alpha\lesssim1$. In the nonreciprocal case, by contrast, we find $Q\approx3/2$ throughout the range. This is consistent with rotation invariance in the $(M_A,M_B)$ plane, as expected for XY universality. We note that two decoupled chains with Gaussian fluctuations would also give $Q=3/2$. Thus, $Q$ distinguishes XY symmetry from two decoupled Ising chains only where the reciprocal data deviate from this value, which applies to $\alpha\lesssim1$ and $\alpha\gtrsim1.6$.

	\section{Effective field theory}
	\label{Sec:effect-field}

	To understand analytically the origin of the XY-like transition from the paramagnet into the swap phase, we construct an effective field theory. We start from the Glauber dynamics of the spins and coarse-grain over blocks of spins~\cite{vanKampen.2007}. In the continuum limit, the local magnetizations $M_\mu(x,t)$ then obey
	\begin{equation}
		\partial_t M_\mu = -M_\mu + \tanh h_\mu + \eta_\mu,
		\label{Mean-field equations}
	\end{equation}
	where the local field is
	\begin{equation}
		h_\mu(x,t) = J\,(\mathcal{K} * M_\mu)(x,t) + K_\mu\,(\mathcal{K} * M_{\bar{\mu}})(x,t),
	\end{equation}
	and $*$ denotes the convolution with the long-range kernel, which we write in the large $N$ limit,
	\begin{equation}
		(\mathcal{K} * M_\mu)(x,t) \equiv \frac{1}{\mathcal{N}_\alpha}\int_{|x-y|\ge1} \mathrm{d}y\,
		\frac{M_\mu(y,t)}{|x-y|^{\alpha}}
		\label{Kacs}
	\end{equation}
	and the appropriate Kac factor $\mathcal N_\alpha=\int_{|x|\ge 1}\mathrm d x\,|x|^{-\alpha}$. The noise $\eta_\mu$ stems from the stochastic spin flips, and takes the white noise form
	\begin{equation}
		\langle\eta_\mu(x,t)\,\eta_\nu(x',t')\rangle=2\,\delta_{\mu\nu}\,\delta(x-x')\,\delta(t-t').
		\label{eq:noise}
	\end{equation}

	We first discuss the mean-field dynamics, which neglects the noise and spatial fluctuations, $M_\mu(x,t)\to M_\mu(t)$. The mean-field equations are~\cite{Avni.2025}
	\begin{align}
		\partial_t M_A &= - M_A + \tanh(J M_A + K M_B),
		\label{meanfield_homog_MA}
		\\
		\partial_t M_B &= - M_B + \tanh(J M_B - K M_A).
		\label{meanfield_homog_MB}
	\end{align}
	Linearizing around the paramagnet gives the eigenvalues $J-1\pm iK$, so that the oscillations set in at the Hopf bifurcation $J_c=1$ with the frequency $\omega_0=K$. Beyond it, the frequency is renormalized by the amplitude,
	\begin{equation}
		\omega\simeq\frac{K}{J}\simeq \omega_0 (1-\delta),
		\label{eq:limit_cycle_frequency}
	\end{equation}
	with the distance $\delta=J-1$ from the bifurcation [App.~\ref{app:limit_cycle}].

	Next, we include spatial fluctuations. We combine the magnetizations into the complex field $\psi(x,t)=M_B(x,t)+iM_A(x,t)$, where its complex conjugate is denoted by $\psi^*$. Near the Hopf bifurcation, $\psi$ is small, and we expand $\tanh x\simeq x-x^3/3$. In the long-wavelength limit, we further replace the convolutions in the cubic terms as $(\mathcal{K}*\psi^*)^3\simeq\psi^{*3}$ and $|\mathcal{K}*\psi|^2(\mathcal{K}*\psi)\simeq|\psi|^2\psi$. The field then evolves as
	\begin{equation}
		\begin{split}
			\partial_t \psi(x,t) ={}& -\psi + \big( J + i K\big)\,(\mathcal{K} * \psi) \\
			& - \frac{1}{4}\big( J^2 + K^2\big)\big( J + i K\big)\,
			|\psi|^2 \psi \\
			&- \frac{1}{12} \big( J - i K\big)^3\psi^{*3}+\xi,
		\end{split}
		\label{diff_psi_beforeav}
	\end{equation}
	with the noise $\xi=\eta_B+i\eta_A$.

	The oscillation of the swap phase can be conveniently absorbed in a frame rotating with the limit cycle, $\psi(x,t)=e^{i\omega t}\,\overline{\psi}(x,t)$ with $\omega$ from Eq.~\eqref{eq:limit_cycle_frequency}. The rotating field $\overline{\psi}$ varies slowly on time scales much longer than $\omega^{-1}$. Averaging over the fast oscillations $\propto e^{-4i\omega t}$, the dynamics of the averaged field obeys
	\begin{equation}
		\partial_t\overline{\psi} = -\Gamma\,\frac{\delta\mathcal{H_{\text{eff}}}}{\delta\overline{\psi}^*}+\overline{\xi},
		\label{Dynamics_relax}
	\end{equation}
	with the complex kinetic coefficient $\Gamma=2(1+iK/J)$. The noise $\overline{\xi}=e^{-i\omega t}\xi$ has the same statistics as $\xi$. The effective Hamiltonian
	\begin{equation}
		\mathcal{H}_{\text{eff}}=\frac{1}{2}\int \mathrm{d}q\, u_2(q)\,|\overline{\psi}_q|^2+\frac{u_4}{4}\int \mathrm{d}x\,|\overline{\psi}(x)|^4
		\label{H_eff!}
	\end{equation}
	is written in mixed momentum-real space form with $\psi(q)=(1/\sqrt{2\pi})\int dx e^{-iqx} \psi(x)$ and has the couplings
	\begin{equation}
		u_2(q)=1-J\tilde{\mathcal{K}}(q),\qquad u_4=\frac{J}{4}(J^2+K^2).
		\label{eq:couplings}
	\end{equation}
	Here,
	\begin{equation}
		\begin{split}
			\tilde{\mathcal{K}}(q)&=\frac{1}{\mathcal{N}_\alpha }\int_{|x|\ge1} \mathrm{d}x\,\frac{e^{-iqx}}{|x|^\alpha}\\
			&=1-a_\alpha |q|^{\alpha-1}-a_2q^2+\cdots
		\end{split}
		\label{Kernel_Transform}
	\end{equation}
	is the Fourier transform of the long-range kernel, expanded for small $q$ and $1<\alpha<3$.

	This effective description has three consequences. First, Eq.~\eqref{Dynamics_relax} describes relaxational dynamics, as in model A of Hohenberg and Halperin~\cite{Hohenberg.1977}, with a complex kinetic coefficient, as for noisy coupled oscillators near a Hopf bifurcation~\cite{Risler.2004,Risler.2005}. Its real part relaxes the field and, together with the noise, obeys detailed balance. Its imaginary part generates a reversible precession that conserves the effective Hamiltonian. Hence, the stationary distribution is $e^{-\mathcal{H}_{\text{eff}}}$~\cite{Graham.1990,Sieberer.2015}: the transition is effectively in equilibrium. Second, whereas Eq.~\eqref{diff_psi_beforeav} is invariant only under fourfold rotations $\psi\to e^{i\pi/2}\psi$ in the $(M_A,M_B)$ plane, averaging over the fast oscillations yields an effective Hamiltonian that is invariant under arbitrary rotations with continuous U(1) symmetry. This emergent symmetry is consistent with the ratio $Q\approx3/2$ found in Sec.~\ref{sec:exponent analysis}. Third, with the two-component field formed by the real and imaginary parts of $\overline{\psi}$, Eq.~\eqref{H_eff!} is the long-range O(2) Hamiltonian in one dimension studied by Fisher \textit{et al.}~\cite{PhysRevLett.29.917}. The transition from the paramagnet into the swap phase is thus expected to belong to the long-range XY universality class, consistent with our finite-size scaling in Sec.~\ref{sec:exponent analysis}.

	The equal kinetic coefficients of the two terms in Eq.~\eqref{Dynamics_relax} hold only to leading order. Deviations from them are irrelevant near the upper critical dimension, where the static exponents are those of the equilibrium O(2) model~\cite{Risler.2005,Sieberer.2015,Fruchart.2026}, but less controlled as $d_{\rm eff}\to2$, i.e., $\alpha\to2$, which may contribute to the observed deviations from the XY prediction.

	Next, we show how fluctuations can shift the critical couplings. At the one-loop level, the quartic term shifts the quadratic coupling by $2u_4\langle|\overline{\psi}|^2\rangle$, with $\langle|\overline{\psi}_q|^2\rangle=2/u_2(q)$ from the stationary distribution. The transition, where the shifted coupling vanishes at $q=0$, then occurs at
	\begin{equation}
		J_c=1+(1+K^2) G, \quad G=\frac{1}{\pi}\int_0^\Lambda\frac{1}{1-\tilde{\mathcal{K}}(q)}dq.
		\label{bending_firstorder}
	\end{equation}
	The integral $G$ depends on the cutoff $\Lambda$ of the long-wavelength approximation. We eliminate it by calibrating with the transition at $K=0$, which gives
	\begin{equation}
		\begin{aligned}
			J_c(K)=1+(1+K^2)(J_c(0)-1).
			\label{Calibration}
		\end{aligned}
	\end{equation}
	This prediction agrees quantitatively with our Monte Carlo data for $K=0.5$ up to $\alpha\approx1.6$, and qualitatively for $K=1$ [Fig.~\ref{Binder_crossing_J_c}(b)]. For larger $\alpha$ and $K$, the predicted transition line deviates from the data since the shift of $J_c$ is not small.

	Equation~\eqref{bending_firstorder} also determines the stability of the swap phase. The integrand of $G$ grows as $|q|^{1-\alpha}$ for small $q$, so that $G$ diverges for $\alpha\geq2$. This is consistent with a stable swap phase only for $\alpha<2$, as for the long-range O(2) model, whose continuous symmetry prevents order for $d_{\rm eff}\leq2$, consistent with Sec.~\ref{Sec: Stability analysis}.

	\section{Conclusion}

	We have studied the criticality of the long-range nonreciprocal Ising chain with Monte Carlo simulations. For the transition out of the swap phase for $\alpha>3/2$, the correlation-length exponent of the nonreciprocal chain departs from that of the reciprocal long-range Ising model toward the long-range XY universality class. This is consistent with a rotation-invariant distribution of the two magnetizations. Our effective field theory explains these observations: averaged over the fast oscillation, the nonreciprocal dynamics relaxes to the stationary state of an equilibrium long-range O(2) Hamiltonian.

	To determine the long-range XY universality more reliably beyond the second order $\epsilon$ expansion which we compared against, one would need additional Monte Carlo simulations of the equilibrium long-range XY chain. The logarithmic corrections expected near $\alpha=3/2$ and $\alpha=2$, and a systematic study of the criticality of the SNIC line remain open points. Future research could extend our findings to dynamical scaling at the transition which is beyond our effective field theory and requires a Keldysh treatment. An exciting prospect will be the experimental realization of the nonreciprocal Ising model with long-range interactions, with available candidates being trapped ions~\cite{Richerme.2014,Jurcevic.2014}, in which nonreciprocal couplings can be engineered via dissipation~\cite{Begg.2024} or via measurement and feedback~\cite{Klocke.2024,Vodenkova.2026,Banerjee.2026}.

\section*{Data availability}
The data and code for this work are deposited on Zenodo~\cite{zhang_2026_25415235} and will become publicly available on 31 December 2027. During the embargo, they are available from the authors upon reasonable request.
	\begin{acknowledgments}

		JK acknowledges support from the Deutsche Forschungsgemeinschaft (DFG, German Research Foundation) under Germany’s Excellence Strategy–EXC– 2111–390814868, DFG grants No. KN1254/1-2, KN1254/2-1, and TRR 360 - 492547816, as well as the Munich Quantum Valley, which is supported by the Bavarian state government with funds from the Hightech Agenda Bayern Plus. Claude Code (Opus 5.5) and GPT Astra 6.3 were used to assist with algebraic checks, code development, and language editing. All AI-assisted material was reviewed and revised by the authors, who take full responsibility for the content.
	\end{acknowledgments}

	\appendix

\section{Monte Carlo simulations}
	\label{app:montecarlo}
	We initialize our system in an ordered state and perform $N$ pairs of Glauber updates per sweep. The Glauber updates are first for a randomly chosen $A$ spin followed by a randomly chosen $B$ spin. We evaluate time derivatives by finite differences over one sweep. For the Binder analysis, we first relax the chains at $K=0$, and then at the target coupling. We calibrate the run lengths with the autocorrelation time for $K=0$ and sample once per sweep. Details on run counts and time schedules for the data sets are provided in the data repository.

For the Binder analysis we bootstrap the simulation tasks 100 times to estimate the covariance between pairs fo different sizes. We add the squared maximum shift from changing the polynomial degree from five to four or six to its diagonal.
We scan the correction powers in Eqs.~\eqref{Critical J_c extrapo} and in Eq.~\eqref{Critical Exponent extrapo}. We report the midpoint of the range of intercepts for $p\geq0.05$, with error bars spanning these intercepts and their individual standard errors. For $\max p<0.05$ over the scanned fits, we show the largest size pair in Figs.~\ref{fig:phase diagram}(d) and~\ref{summary_3x1}.

	\section{Mean-field phase diagram}
	\label{app:mf_phase_diagram}

\begin{figure}[!t]
		\centering
		\includegraphics[width=1\linewidth]{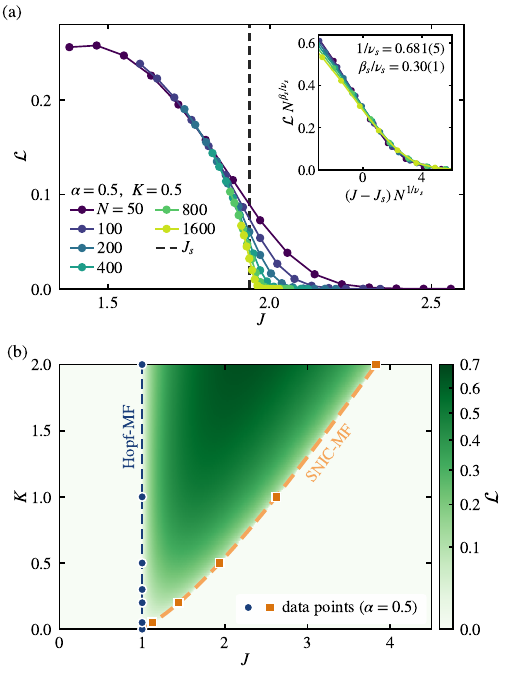}
		\caption{Mean-field phase diagram. (a) Angular momentum $\mathcal{L}$ near the SNIC bifurcation for several system sizes. Inset: data collapse with the exponents $1/\nu_s$ and $\beta_s/\nu_s$ and the critical coupling $J_s$. Parentheses give bootstrap errors for the chosen fit window. (b) Heat map: angular momentum $\mathcal{L}$ from Eqs.~\eqref{meanfield_homog_MA}--\eqref{meanfield_homog_MB}. Dashed lines: mean-field Hopf and SNIC bifurcations. Symbols: Monte Carlo transition points (Sec.~\ref{sec:exponent analysis}). Error bars from bootstrap include fit variation for Binder crossings. Parameters for the collapse: $\alpha=0.5, K=0.5$.}
		\label{Mean-field heatmap}
	\end{figure}

	Figure~\ref{Mean-field heatmap}(a) shows a data collapse of $\mathcal{L}$ for different system sizes to determine the critical coupling strength of the SNIC bifurcation in the phase diagram. We use the transition points, which was obtained from the finite-size collapse together with those from the Binder crossings, Eq.~\eqref{Critical J_c extrapo}. We plot them in the $(J,K)$ parameter space, see Fig.~\ref{Mean-field heatmap}(b). The mean field boundaries are obtained by solving the mean field equations Eqs.~\eqref{meanfield_homog_MA}--\eqref{meanfield_homog_MB} numerically, and locating the transition from the corresponding order parameters.
	At $\alpha=0.5$ we find excellent agreement of the  finite-size collapse with mean-field theory.

	\section{Mean-field limit cycle}
	\label{app:limit_cycle}
	For homogeneous magnetizations, we combine them into $\psi(t)=M_B(t)+iM_A(t)$. Expanding Eqs.~\eqref{meanfield_homog_MA}--\eqref{meanfield_homog_MB} to third order with $\tanh x\simeq x-x^3/3$ gives
	\begin{equation}
		\begin{split}
			\partial_t\psi ={}& (J-1+iK)\,\psi - \frac{1}{4}(J^2+K^2)(J+iK)\,|\psi|^2\psi\\
			& - \frac{1}{12}(J-iK)^3\,\psi^{*3}.
		\end{split}
		\label{eq:meanfield_complex}
	\end{equation}
	Writing $\psi=r_0\,e^{i\theta}$, the last term oscillates as $e^{-4i\theta}$ and averages out over one period. Close to the Hopf bifurcation, the phase rotates with constant angular velocity, $\theta\simeq \omega t$. We find the normal form of a Hopf bifurcation~\cite{Strogatz.2018},
	\begin{equation}
		\begin{split}
			\partial_t r_0 &= (J-1)r_0 - \frac{J}{4}(J^2+K^2)r_0^3,\\
			\partial_t\theta &= K - \frac{K}{4}(J^2+K^2)r_0^2 .
		\end{split}
		\label{eq:meanfield_polar}
	\end{equation}
	For $J>1$, the radius saturates at $r_0^2=4(J-1)/[J(J^2+K^2)]$, which implies Eq.~\eqref{eq:limit_cycle_frequency} with $\omega=\partial_t\theta$.

\section{Second-order \texorpdfstring{$\epsilon$}{epsilon} expansion}
\label{app:fmn}
We give the critical exponents for the long-range O($n$) model in one dimension~\cite{PhysRevLett.29.917}. Denoting $n=1$ for Ising and $n=2$ for XY symmetry, they are, to second order in $\bar{\epsilon}=(2\alpha-3)/(\alpha-1)$,
\begin{align}
	1/\nu&=(\alpha-1)/\gamma,
	\\
	\frac{1}{\gamma}&=1-\frac{n+2}{n+8}\,\bar{\epsilon}-\frac{(n+2)(7n+20)}{(n+8)^3}\,A_\alpha\,\bar{\epsilon}^2,
	\label{eq:fmn}
\end{align}
with $A_\alpha=(\alpha-1)\left[\Psi(1)-2\Psi\!\left(\tfrac{\alpha-1}{2}\right)+\Psi(\alpha-1)\right]$ and the digamma function $\Psi$.

	\newpage
	\bibliographystyle{apsrev4-2}
	\bibliography{bibliography}

\end{document}